# An implication of the Schwarzschild equation and its observational verification

Miklos Zagoni[1]

[1]Eotvos Lorand University, Faculty of Natural Sciences, Budapest, Hungary (retired)

**Abstract.** Schwarzschild’s gray two-stream approximation, describing radiative transfer in the Sun’s atmosphere, consists of three terms. Emden realized early that in planetary applications the difference of the second and the first terms requires a discontinuity in temperature at the surface; but in the same sentence he added that this discontinuity is largely diminished by conduction of heat and evaporation. The resulting expression for the net radiative surplus at the surface describes the convective flux (radiative-convective equilibrium) and states its equality with half of the outgoing longwave radiation (OLR) at the top of the atmosphere (TOA). This equality is widely reproduced in standard textbooks on atmospheric physics and radiation and is also discussed in university lecture notes on radiative transfer. This equation applies to clear-sky conditions. For Earth-like atmospheres, a second relationship follows as a direct consequence, also for clear-sky conditions. Their all-sky versions can easily be formulated, yielding a total of four theoretical radiative transfer equations. The observational verification of these equations has so far been lacking, owing to the absence of reliable global-mean data. In this brief technical paper, we test all four relationships on more than two decades of observation-based NASA CERES satellite data, and the all-sky equations on global energy and water-cycle data as provided by the GEWEX program.

## 1 Introduction

Schwarzschild’s (1914) differential equation provides the physical basis for calculating the radiative effects of infrared-active gases in the atmosphere. It was originally formulated in the context of radiative transfer in the Sun’s atmosphere. An earlier version (Schwarzschild 1906, Eq. 11) provides a plane-parallel approximation to the same problem, either in its original gray form (neglecting the frequency dependence of absorption and emission) or extended to include frequency-dependent parameters (e.g., Goody 1964, Eq. 2.115; Goody and Yung 1989, Eq. 2.146). These relationships can be derived from first principles (Milne 1930).

Emden (1913) recognized that applying this solution to a planetary atmosphere, with a black surface introduced as the lower boundary, requires a discontinuity in the blackbody function at the surface under radiative equilibrium. This corresponds to a temperature jump (*Temperatursprung*) between the surface and the atmosphere immediately above it. In the same passage, however, Emden noted that, under actual atmospheric conditions, this jump is greatly diminished by the evaporation of water and heat conduction.

The relationship describing the net radiative flux at the surface is given by the difference between the second and first terms of Schwarzschild’s equation (1906, Eq. 11). It is derived explicitly by Houghton (1977, Eq. 2.13), who illustrates its physical meaning in Fig. 2.4, noting that “such a steep lapse rate is very unstable with respect to vertical motion, and will soon be destroyed by the process of convection.” The same phenomenon is discussed by Chamberlain (1978, 1987, Eq. 1.2.29, Fig. 1.4), who also draws attention to the “discontinuity at the ground.”

A similar explanation appears in Stephens’s (1992) university lecture notes on radiative transfer. Equations (6.10a) and (6.10b) give

$$\sigma T_s^4 - \sigma T^4(\tau_s) = \frac{F_\infty}{2}. \tag{1}$$

The accompanying description states that these solutions “predict a discontinuity between the surface temperature $T_S$ and the air temperature just above the ground $T(\tau_S)$,” adding that “This radiative equilibrium profile is unstable w.r.t. vertical motion and is destroyed by convection.” The same physical interpretation is found in several standard university textbooks and handbooks. Zdunkowski, Trautmann, and Bott (2008, Eq. 6.155) describe a temperature jump $\Delta T_g$ between the surface temperature $T_g$ and the lowest atmospheric layer $T(\tau_g)$, explicitly noting the discontinuity in the temperature profile. Andrews (2010) likewise identifies a discontinuity between the bottom of the atmosphere and the ground, adding that “Inclusion of convection in a model removes the temperature discontinuity”. Salby (1996, 2012, Eq. 8.67, Fig. 8.20) also states that radiative equilibrium predicts a discontinuity at the surface, with the ground warmer than the overlying air. More recently, Ambaum (2021, Eq. 10.56) describes the temperature discontinuity as unstable in practice and explains that turbulent heat exchange removes it.

These treatments describe the same physical content: the net radiative surplus energy at the surface (the difference of the absorbed and emitted radiation, $R_N$) is balanced by non-radiative (convective) fluxes as the sum of sensible heat and latent heat (evaporation). In radiative-convective equilibrium, the surface radiative surplus is equal to half the outgoing longwave radiation (OLR) at the top of the atmosphere. Thus, for clear-sky conditions, $R_N = \text{OLR}/2$. This is our Eq. (1).

Despite its appearance in the theoretical literature and its widespread reproduction in atmospheric radiation theory, this relationship has not, to our knowledge, been subjected to a systematic observational test using global-mean satellite datasets. Here, we perform such a test using NASA's Clouds and the Earth's Radiant Energy System (CERES) Energy Balanced and Filled (EBAF) data products, and, for all-sky data, a global mean dataset from the GEWEX (Global Energy and Water Exchanges) project.

Our initial investigation used two sources of global-mean data from the CERES EBAF Edition 2.8 period. The first was the CERES EBAF-Surface Data Quality Summary (published March 27, 2015), specifically Table 4-1, presenting global annual-mean fluxes for the ten-year period from March 2000 through February 2010. The second was a presentation by Rose et al. (2017) at a CERES Science Team Meeting in May 2017, covering an extended sixteen-year period from March 2000 through February 2016. The latter source has the additional advantage of reporting flux values to two decimal places.

Section 2 (Data) presents the datasets and the observational test of Eq. (1). In Section 3 (Implication: Equation 2), we create a second relationship (still under clear-sky conditions). Section 4 (Implication: All-sky extension) creates the all-sky versions of these equations. We first examine the two all-sky relationships using 30 years of GEWEX data products, then test all the four relationships against the more recent CERES EBAF Editions 4.1 and 4.2, each covering more than two decades of observations. In a companion paper (Zagoni 2026), we obtain a solution to the set of these four equations and test it against available global-mean flux distributions. Implications of this solution will be investigated for additional components of the global-mean energy budget not included in the original four relationships, such as reflected solar radiation at the TOA.

## 2 Data

The first reliable global annual mean data were available in the CERES mission, published in their EBAF-Surface Edition 2.8 Data Quality Summary, released on March 27, 2015, Table 4-1, 10 years of data (120 monthly means). Two years later, Rose et al. (2017) presented a Science Team Meeting talk (available in the CERES Science Team Meeting presentation archive), with an extended time period (16 years, from March 2000 through February 2016), data reported to two decimal places, see Table 1.

| Flux Component | CERES EBAF Surface Ed2.8, Table 4-1, 10 years | Rose et al. (2017) 16 years |
|---|---|---|
| TOA LW (clear-sky) | 265.7 | 265.59 |
| TOA Net (all-sky) | 0.63 | |
| Surface LW down (clear-sky) | 316.0 | 316.27 |
| Surface LW up (clear-sky) | 398.0 | 398.40 |
| Surface SW down (clear-sky) | 243.9 | 244.06 |
| Surface SW up (clear-sky) | 29.7 | 29.74 |
| Surface Net (clear-sky) | 132.2 | 132.19 |

***Table 1**. CERES EBAF-Surface Ed2.8 Data Quality Summary (March 27, 2015), Table 4-1, Global annual mean fluxes using data from March 2000 through February 2010; and Rose et al. (2017), CERES Science Team Meeting presentation, 16 May 2017, data from March 2000 through February 2016 ($Wm^{-2}$ each)*

In these notations [with $\sigma T_s^4$ = Total absorbed and emitted energy at the surface; $\sigma T^4(\tau_s)$ = Surface emitted LW up; and $F_\infty$ = TOA LW up = OLR], with CERES data, Eq. (1) reads:

Surface Net (clear-sky) = Surface [LW down – LW up + SW down – SW up] (clear-sky) = TOA LW (clear-sky) / 2

132.2 = 316.0 – 398.0 + 243.9 – 29.7 = 265.7/2 – 0.65

The equation is valid with a difference of 0.65 $Wm^{-2}$, which is in the same order of magnitude of the indicated TOA Net (all-sky) of 0.63 $Wm^{-2}$.

Using the data of Rose et al. (2017):

132.19 = 316.27 – 398.40 + 244.06 – 29.74 = 265.59/2 – 0.605 $Wm^{-2}$; the agreement over the extended time period is even better. The fit is convincing enough to trust the equation and continue investigations into its implications.

## 3 Implication: Equation (2)

Equation (1), according to Stephens (1992), describes “a discontinuity between the surface temperature and the air temperature just above the ground”, that is, between the surface and the bottom of the atmosphere, balanced by convection, and being equal $F_\infty/2$, that is, OLR/2 (clear-sky). CERES Science Page states it this way: “Globally averaged, the surface has a net surplus of radiant energy while the atmosphere has a net loss. To make up for this imbalance, sensible (conduction & convection) and latent heat (evaporation) are transferred from the surface to the atmosphere.” (https://ceres.larc.nasa.gov/science/). With this terminology, it should be noted that the bottom of the atmosphere has also a net surplus of radiant energy, compared to the top of the atmosphere, which is called the greenhouse effect, defined as G = Surface LW up – TOA LW up (Raval and Ramanathan 1989; Inamdar and Ramanathan 1997), balanced by the same convection as well, therefore being also equal to $F_\infty/2$:

$$G = \sigma T^4(\tau_s) - F_\infty = \frac{F_\infty}{2}$$

So $\sigma T^4(\tau_s) = 3\frac{F_\infty}{2}$, and, from Eq. (1) [ $\sigma T^4(\tau_s) = \sigma T_s^4 - \frac{F_\infty}{2}$ ] it follows that:

$$\sigma T_s^4 = 2F_\infty \tag{2}$$

Equation (2) states that the total absorbed radiative energy [which, in equilibrium, equals the total surface upward emitted LW radiative energy + the non-radiative (convective) fluxes] equals twice the outgoing longwave radiation at TOA (in the clear-sky). Let us describe it in this convention as well: $R_T$ (clear-sky) = 2OLR(clear-sky).

Let us test this relationship against the CERES data: Surface total (clear-sky) = Surface [LW down + SW down – SW up] (clear-sky) = 2 TOA LW (clear-sky): $530.2 = 316.0 + 243.9 – 29.7 = 2 \times 265.7 – 1.2$ $Wm^{-2}$.

With Rose et al. (2017) data: $530.59 = 316.27 + 244.06 – 29.74 = 2 \times 265.59 – 0.59$ $Wm^{-2}$;

The difference on the extended, 16-year dataset is practically the same as that of Eq. (1).

Let us control the above result of $\sigma T^4 (\tau_s) = 3\frac{F_\infty}{2}$ [that is, Surface LW up = (3/2)OLR(clear-sky)] on Rose et al. (2017) data: $398.40 = (3/2) \times 265.59 + 0.015$ $Wm^{-2}$.

From here, formally, the normalized clear-sky greenhouse factor, defined as g = G/(Surface LW up) = (Surface LW up – TOA LW up)/(Surface LW up) is $g = 1/3$. On the data: $g = (398.40 – 265.59)/398.40 = 0.333358$. Notice that Ramanathan and Inamdar (2006) state: “the normalized $g_a$ is 0.33, i.e., the atmosphere reduces the energy escaping to space by a factor of 1/3”.

At this point, let us turn to the most recent CERES EBAF Ed4.2.1 dataset, covering 26 consecutive years from April 2000 through March 2026, and use data from the NetCDF file to five decimal places (each clear-sky): Surface LW up = 399.00681, TOA LW up = 266.00641, hence G = 133.00040, and g = 0.33333.

Note that Eq. (2) is not a formal consequence of Eq. (1) alone; we additionally utilized the relationship $G = F_\infty/2$ from above. But a relevant textbook (Hartmann 1994, Eq. 3.54, Figs. 3.10–3.11) presents the derivation in the opposite direction: Eq. (1) as coming from Eq. (2). In summary: the clear-sky greenhouse factor agrees with the theoretical value of 1/3 to five decimal places. This suggests that the Earth’s surface–atmosphere system in the annual global mean follows the clear-sky Eqs. (1) and (2) with high accuracy.

This also implies that, in clear-sky conditions, the theoretical flux ratios are G : TOA LW up : Surface LW up : $R_T$ = 1 : 2 : 3 : 4. This result is utilized in Zagoni (2026) where a solution of the equations is presented.

## 4 Implication: All-sky extension

Equations (1) and (2) were defined for clear-sky conditions. It is easy to introduce their all-sky versions, by separating atmospheric radiation transfer from the longwave cloud radiative effect (LWCRE).

Let us generate Eq. (3) as the all-sky version of Eq. (1) as:

$$R_N \text{ (all-sky)} = [\text{OLR(all-sky)} – \text{LWCRE}]/2, \tag{3}$$

and Eq. (4) from Eq. (2) as

$$R_T \text{ (all-sky)} = 2\text{OLR(all-sky)} + \text{LWCRE}. \tag{4}$$

Table 2 presents the four equations using data from CERES EBAF Ed4.1 (April 2000 through March 2022), and Ed4.2 (April 2000 through March 2026).

| | SFC SW down | SFC SW up | SFC LW down | SFC LW up | TOA LW, LWCRE | Diff |
|---|---|---|---|---|---|---|
| Ed4.1 | | | | | | |
| Eq.(1) clear-sky | 240.8680 | –29.0724 | 317.4049 | –398.5211 | 266.0122 / 2 | –2.3267 |
| Eq.(2) clear-sky | 240.8680 | –29.0724 | 317.4049 | | 2 × 266.0122 | –2.8238 |
| Eq.(3) all-sky | 186.8544 | –23.1629 | 345.0108 | –398.7550 | (240.2450–25.7672)/2 | +2.7083 |
| Eq.(4) all-sky | 186.8544 | –23.1629 | 345.0108 | | 2 × 240.2450+25.7672 | +2.4450 |
| | | | | | Mean difference | +0.0007 |
| Ed4.2 | | | | | | |
| Eq.(1) clear-sky | 240.9690 | –29.6514 | 318.3627 | –399.0068 | 266.0064 / 2 | –2.3297 |
| Eq.(2) clear-sky | 240.9690 | –29.6514 | 318.3627 | | 2 × 266.0064 | –2.3325 |
| Eq.(3) all-sky | 187.1344 | –23.4117 | 346.4731 | –398.8196 | (240.4708–25.5356)/2 | +4.0017 |
| Eq.(4) all-sky | 187.1344 | –23.4117 | 346.4731 | | 2 × 240.4708+25.5356 | +3.8117 |
| | | | | | Mean difference | +0.7878 |

***Table 2**. Verification of the four equations on CERES data, Ed4.1 (April 2000 through March 2022), Ed4.2 (April 2000 through March 2026). The difference of the individual equations in Ed4.1 is less than ± 3 $Wm^{-2}$, in Ed4.2, close to or less than ± 4 $Wm^{-2}$. The mean bias of the four equations is close to zero on the first set, and in the magnitude of Earth energy imbalance in the second.*

The virtually zero mean difference (0.0007 $Wm^{-2}$) in Ed4.1 raises the question of whether these equations represent an arithmetic identity. However, we have been unable to identify any combination of radiative fluxes that could explain this physical equivalence. The increase in the all-sky deviation in Ed4.2 may reflect a technical change in the data product rather than a physical change associated with Earth’s energy imbalance (EEI).

Hartmann (2016), with widespread references to IPCC reports, offers a global and annual average radiative and nonradiative energy-flow diagram (Figure 2.4) and an LWCRE = 26 $Wm^{-2}$ (Table 3.2). Using these data, Eq. (3) [Thermals + Latent heat = (OLR – LWCRE)/2] yield $20 + 88 = (239 – 26)/2 + 1.5$ $Wm^{-2}$; and Eq. (4), the total radiative energy input into the surface [Solar radiation absorbed by surface + Infrared absorbed = 2OLR + LWCRE] yields $160 + 345 = 2 \times 239 + 26 + 1$ $Wm^{-2}$. But here a 0.6 $Wm^{-2}$ net radiative energy into the surface is taken into account; with data of total energy release by the surface, Eq. (4) [Thermals + Latent heat + Infrared emission from surface = 2OLR + LWCRE] results $20 + 88 + 396 = 504 = 2 \times 239 + 26$; here the equality is exact.

The two all-sky equations can also be tested against the 30-year GEWEX dataset. Utilizing the equality of $R_N$ = LE + H from Stephens et al. (2023, Fig. 2), where $R_N$ is the net radiation, H is the annually and globally averaged surface sensible and LE the latent heat, Eq. (3) can be expressed as $R_N$ = LE + H = (Outgoing LW – LWCRE)/2. Using data from Fig. SB3, and LWCRE from an earlier study by the same author (Stephens et al. 2012, Figure B1) as 26.7 $Wm^{-2}$, we have $81.1 + 25.4 = (239.5 – 26.7)/2 + 0.1$. Thus, the equality holds to within 0.1 $Wm^{-2}$ (noting the uncertainty ranges of about ± 6 $Wm^{-2}$ or even ± 9 $Wm^{-2}$).

Equation (4), the total radiative energy absorbed at the surface, reads: $R_T$ = Absorbed SW + All-sky emission (from the atmosphere to the surface) = 2 × Outgoing LW + LWCRE; with the data of Fig. SB3 and the LWCRE used above, we have $R_T = 160.7 + 345.1 = 2 \times 239.5 + 26.7 + 0.1$ $Wm^{-2}$; again, Eq. (4) holds with the same small difference as Eq. (3).

At this point, the question can also be turned around. If we assume the validity of the equations, they can be used to assess other published global datasets. Table 3 presents data from Wild (2020), including CMIP6 and CMIP5 climate model results, as well as data from Wild et al. (2015) and Kato et al. (2018). For CMIP6, both TOA LW up (OLR) and LWCRE appear to be too low, and may account for most of the deviation. Both quantities appear to be better represented in the earlier CMIP5 models, where, however, surface solar down and solar absorption may be the main sources of deviation. In Wild et al. (2015), both solar and longwave absorption at the surface are too low, while all-sky longwave absorption appears considerably lower than in the CERES data. Kato et al. (2018), based on CERES EBAF Ed4.0 data, are close to the recent best estimates at the surface, although clear-sky OLR is higher. Overall, these datasets show larger deviations than the most recent CERES and GEWEX data.

On the other hand, if a researcher places greater confidence in one of these datasets, the observed biases may instead be regarded as a basis for proposing modifications to, and further improvements of, the equations.

| | SFC SW down | SFC SW up | SFC LW down | SFC LW up | TOA LW up, LWCRE | Diff |
|---|---|---|---|---|---|---|
| CMIP6 | | | | | | |
| Eq.(1) clear-sky | 245 | –30 | 318 | –400 | 262/2 | +2 |
| Eq.(2) clear-sky | 245 | –30 | 318 | | 2 × 262 | +9 |
| Eq.(3) all-sky | 187 | –24 | 344 | –400 | (238–24)/2 | 0 |
| Eq.(4) all-sky | 187 | –24 | 344 | | 2 × 238 + 24 | +7 |
| | | | | | Mean bias | +4.5 |
| CMIP5 | | | | | | |
| Eq.(1) clear-sky | 250 | –31 | 315 | –399 | 263/2 | +3.5 |
| Eq.(2) clear-sky | 250 | –31 | 315 | | 2 × 263 | +8 |
| Eq.(3) all-sky | 190 | –25 | 340 | –399 | (238 – 25)/2 | –0.5 |
| Eq.(4) all-sky | 190 | –25 | 340 | | 2 × 238 + 25 | +4 |
| | | | | | Mean bias | +3.75 |
| Wild et al. 2015 | | | | | | |
| Eq.(1) clear-sky | 247 | –33 | 314 | –398 | 267/2 | –3.5 |
| Eq.(2) clear-sky | 247 | –33 | 314 | | 2 × 267 | –6 |
| Eq.(3) all-sky | 185 | –25 | 342 | –398 | (239 – 28)/2 | –1.5 |
| Eq.(4) all-sky | 185 | –25 | 342 | | 2 × 239 + 28 | –4 |
| | | | | | Mean bias | –3.75 |
| Kato et al. 2018 | | | | | | |
| Eq.(1) clear-sky | 244 | –30 | 314 | –398 | 268/2 | –4 |
| Eq.(2) clear-sky | 244 | –30 | 314 | | 2 × 268 | –8 |
| Eq.(3) all-sky | 187 | –23 | 344 | –398 | (240 – 28)/2 | 4 |
| Eq.(4) all-sky | 187 | –23 | 344 | | 2 × 240 + 28 | 0 |
| | | | | | Mean bias | –2 |

***Table 3**. The four equations as represented in climate models and current global data assessments (CMIP6, CMIP5, Wild et al. 2015 and Kato et al. 2018). Data taken from Wild (2020). If we assume the four equations to be correct, the accuracy of other global mean estimates might be evaluated. All of these four data sources show larger deviations from the equations than the CERES EBAF Ed2.8 and Ed4.1, Ed4.2 datasets. References are given in the original paper.*

As the two all-sky equations are supported by the 30-year GEWEX dataset and the 26-year CERES data products, and the four equations perform with high accuracy in the full available CERES data record, these results are encouraging enough to trigger further investigation into a solution of the four equations in their original form, which we hope to present in a subsequent paper.

## 5 Discussion and Summary

Schwarzschild’s equation (1906, Eq. 11) describes absorption and emission in the Sun’s atmosphere in a gray, plane-parallel approximation. There is an arithmetic consequence for planetary applications, describing a direct relationship between the net radiation at the surface and the top of the atmosphere (TOA), independently of the optical depth, being equal to half of the effective emission (outgoing longwave radiation) of the system at TOA. This equation has been reproduced in standard university textbooks over the past sixty years. In the absence of reliable global observational data, its verification has so far been lacking. We test this relationship on several CERES datasets and demonstrated its validity within the acknowledged uncertainty of the observations. For Earth’s atmosphere, there is no reference to clouds in the equation. We created a second equation for the clear-sky as an implication of the first, and found to be supported by the data with the same accuracy. Then the all-sky versions of these relationships were introduced, including the LWCRE. The individual equations are satisfied to within approximately ±4 $Wm^{-2}$, while their mean signed deviation is virtually zero (0.0007 $Wm^{-2}$) for CERES EBAF Edition 4.1 and comparable in magnitude to Earth’s energy imbalance (0.8 $Wm^{-2}$) for Edition 4.2. The all-sky equations are satisfied with a difference of 0.1 $Wm^{-2}$ on 30 years of GEWEX data. Checking the equations on CMIP data, larger differences appear as well, owing to modeling differences. We conclude that these equations describe an equilibrium state of the global mean energy flow system of Earth, against which observed deviations can be assessed.

## Data Availability

CERES EBAF Ed4.1 and Ed4.2 data were downloaded from the NASA CERES website using the NASA Langley Research Center CERES ordering tool at https://ceres.larc.nasa.gov/data. CERES EBAF-Surface Ed2.8 Data Quality Summary was downloaded from https://ceres.larc.nasa.gov/documents/DQ_summaries/CERES_EBAF-Surface_Ed2.8_DQS.pdf. Presentation of Rose et al. (2017) was obtained from https://ceres.larc.nasa.gov/documents/STM/2017-05/12_Rose.Sfc_Ebaf.CSTM.20170516.pdf. The main results and all the data presented in this paper were previously reported by the author in a series of contributed science presentations at NASA CERES Science Team Meetings between 2017 and 2026. The presentations are publicly available at https://ceres.larc.nasa.gov/science/presentations/.